# Do multi-model blends beat a large operational ensemble? A pre-specified test of calibrated sub-seasonal rainfall forecasts for Mexico

Mauricio López-Reyes[1,2] and Jonathan Jesús Martínez-Guzmán[2]

[1] Instituto de Astronomía y Meteorología, Universidad de Guadalajara, Guadalajara, Jalisco, Mexico

[2] Geosmet, Agencia Mexicana de Meteorología, Arandas, Jalisco, Mexico

Short title: Multi-model sub-seasonal rainfall forecasts for Mexico

Corresponding author: Mauricio López-Reyes (mauricio.lopez@academicos.udg.mx; ORCID 0000-0001-8138-4269)

Jonathan Jesús Martínez-Guzmán (jonathan.martinez.@29hotmail.com)

## Abstract

Sub-seasonal precipitation forecasts reach meteorological services from several global centres with different delays and ensemble sizes and no regional calibration. This study quantifies the skill deliverable over Mexico on a twice-weekly schedule, with each system contributing its latest published run, and tests whether a calibrated multi-model blend improves on the best single system. Hindcasts of five systems (2005–2016) were combined by ridge regression for nine regions and 32 states. In cross-validation the blend raises the weeks 3–4 anomaly correlation of calibrated ECMWF from 0.36 to 0.42. The frozen design was then applied once to the archived operational forecasts of 622 issue dates (2020–2026), where the blend attains correlations of 0.77, 0.54 and 0.47 for week 1, week 2 and weeks 3–4 and improves on calibrated ECMWF in weeks 1 and 2. At weeks 3–4 the gain is significant against CHIRPS ($p = 0.005$) and not against the CPC gauge analysis ($p = 0.065$), failing the pre-set criterion. A post hoc analysis attributes this outcome to ensemble size. Operational ensembles are up to nine times larger than hindcast ensembles, whose sampling noise attenuates the regression. An errors-in-variables correction raises the weeks 3–4 skill of ECMWF alone; the blend then keeps an advantage in week 2 and, at weeks 3–4, in winter and spring. The strength of the predicted anomaly identifies the forecasts that can be trusted: at weeks 3–4 the strongest quartile has the correct sign in 80% of cases and the weakest has no skill. Skill is highest in summer over southern Mexico and derives from the ENSO-related circulation.

## 1. Introduction

Decisions on reservoir operation, planting dates, transport logistics and civil protection in Mexico are often taken two to four weeks ahead. This range lies between medium-range weather prediction, in which skill derives from the atmospheric initial state, and seasonal prediction, in which it derives from slowly varying boundary conditions (Robertson et al., 2015; White et al., 2017, 2022). Several operational centres run ensemble systems that cover it, and their hindcasts and forecasts are distributed through the Subseasonal-to-Seasonal (S2S) Prediction Project database (Vitart et al., 2017). Global assessments agree that precipitation skill decays quickly after the second week, that it is higher in the tropics and during active phases of ENSO and the Madden–Julian oscillation (MJO), and that the probabilities require calibration (Li and Robertson, 2015; Vitart, 2017; Vitart and Robertson, 2018; de Andrade et al., 2019; Domeisen et al., 2022).

For Mexico the evidence is limited. The country spans the North American monsoon in the northwest (Adams and Comrie, 1997), a bimodal rainy season with a midsummer drought over the south and centre (Magaña et al., 1999), winter rainfall controlled by the subtropical jet in the north, and tropical cyclones on both coasts. Continental-scale studies of multi-model calibration include Mexico as a few grid cells at the edge of the domain (DelSole et al., 2017; Vigaud et al., 2017). Regional studies have addressed North American monsoon rainfall (Prein et al., 2022) and the rainy season and midsummer drought of Mesoamerica (Kowal et al., 2024; García-Franco et al., 2025). To our knowledge, no calibrated multi-model product for the whole country has been evaluated under the data constraints of an operational service.

Hindcast-based skill is usually given at the initialization date of each model, as if the forecast were available at once. In practice the models start on different days of the week, extend to different lead times and are released with delays of one day to more than a week. A service that issues a product twice a week must use, for each model, the most recent run already published, and the skill of that product is lower than the skill at initialization.

Two further questions affect the design of such a product. Hybrid approaches that add climate indices or machine-learning predictors to model output have shown gains over the United States (Hwang et al., 2019; Mouatadid et al., 2023), and learned global models have been reported to compete with conventional systems at these ranges (Chen et al., 2024); whether such additions help in a region with a 12- to 20-year hindcast and strongly seasonal rainfall has not been tested. For seasonal prediction, part of the gain from multi-model combination is known to come from correcting the overconfidence of each ensemble, and a single well-calibrated system can match it in part (Doblas-Reyes et al., 2005; Hagedorn et al., 2005; Weigel et al., 2008, 2009). That comparison is normally made on hindcasts, whose ensembles are several times smaller than operational ones. Because the skill of an ensemble mean and the regression coefficients that calibrate it both depend on ensemble size (Buizza and Palmer, 1998; Richardson, 2001; Kharin and Zwiers, 2003; Leutbecher, 2019), a scheme trained on hindcasts may behave differently in operations, and conclusions drawn from many comparisons on the same few years are exposed to selection effects that only a test specified in advance can detect.

This paper evaluates the sub-seasonal precipitation forecasts of six global systems over Mexico on a common period and quantifies how much a calibrated multi-model blend improves on the best single calibrated model when the publication delay of each system is imposed. It also tests whether climate indices, seasonal-model anomalies, initial-state circulation predictors or state-dependent weights add skill. The blend was then tested once on the operational forecasts of October 2020–September 2026, which had no part in its development. Those forecasts were retrieved from the archives, so the test emulates the issue schedule retrospectively; the models and the statistical criterion were fixed beforehand in a dated project record, without external registration (section 3.5). The analysis that followed the test, which relates its outcome to the difference in ensemble size between hindcasts and operations, is post hoc and is identified as such. Section 6 sets out the limitations of the study and their consequences for an operational service in Mexico, where the blend has been issued routinely since December 2026 under the name SUB-GEOSMET.

## 2. Data

Daily accumulated precipitation was retrieved from the S2S database (Vitart et al., 2017) at the ECMWF Data Store, on its 1.5° grid, for ECMWF, ECCC, UKMO, KMA and HMCR. The GEFSv12 reforecast (Guan et al., 2022; Zhou et al., 2022) was obtained from the NOAA open-data archive and averaged to 1.5°. Table 1 lists the configurations. Systems with on-the-fly hindcasts were taken from the model version operational in 2025 (MacLachlan et al., 2015; Lin et al., 2016; Vitart et al., 2022); the UKMO and KMA systems are both based on GloSea. Two criteria set by the intended operational use determined the selection: a hindcast overlapping the common period, and forecasts released within days of initialization under a licence that permits operational use. Under the S2S licence in force in December 2026, the data of ECCC, ECMWF,

HMCR, KMA, NCEP and UKMO are published under CC BY 4.0, and real-time forecasts become accessible 48 hours after initialization, or one week after it for UKMO. The systems that the database distributes under a non-commercial licence were not considered, and the NCEP CFSv2 was discarded because its hindcast ends in 2010. The common period is 2005–2016, bounded by the start of the ECMWF hindcast and the end of the two GloSea hindcasts.

The operational forecasts of October 2020–September 2026 were retrieved in December 2026 from the same archives, on the start days that the operational protocol would have used (Table S1); they were not captured in real time. The delays of Table 1 are those of present dissemination: 2 days for the systems released after 48 hours, 8 days for UKMO, and 1 day for GEFS and for ECCC, whose raw ensemble is published on the day of the run at the MSC Datamart, although the ECCC forecasts used here come from the S2S archive. Operational ensembles differ in size from the hindcast ensembles (Table 1). ECMWF ran 51 members twice a week until June 2023 and has run 101 members daily since cycle 48r1. ECCC runs 21 members; until June 2024 it started on Thursdays only and extended to 32 days. The UKMO and KMA forecasts in the S2S database hold four members per start date (eight for KMA from June 2023) and were used as such, without pooling start dates into a lagged ensemble. For GEFS, the design fixed the control and the first ten perturbed members of the 31-member operational ensemble, to match the 11-member reforecast on which the regression was trained.

**Table 1.** Sub-seasonal systems evaluated. Hindcast start dates per year and length refer to the hindcast; ensemble sizes are given for the hindcast and for the real-time forecasts of 2020–2026; the last column gives the delay between initialization and public availability assumed in the operational protocol. Only hindcast starts of 2005–2016 enter the training. HMCR was evaluated but not retained in the blend (section 4.2).

| System | Hindcast years | Start dates | Hindcast members | Real-time members | Length (d) | Starts, 2005–2016 | Delay (d) |
| --- | --- | --- | --- | --- | --- | --- | --- |
| ECMWF (IFS, 2025 | 2005– | every 2 days | 11 | 51; 101 from | 46 | 2,232 | 2 |

| System | Hindcast years | Start dates | Hindcast members | Real-time members | Length (d) | Starts, 2005–2016 | Delay (d) |
| --- | --- | --- | --- | --- | --- | --- | --- |
| version) | 2024 | | | June 2023 | | | |
| GEFSv12 (NCEP) | 2000–2019 | weekly (Wed) | 11 | 11 (of 31) | 35 | 626 | 1 |
| ECCC (GEPS 8) | 2001–2020 | twice weekly | 4 | 21 | 39 | 1,248 | 1 |
| UKMO (GloSea) | 1993–2016 | 1, 9, 17, 25 of month | 7 | 4 | 60 | 576 | 8 |
| KMA (GloSea) | 1993–2016 | 1, 9, 17, 25 of month | 7 | 4; 8 from June 2023 | 60 | 576 | 2 |
| HMCR | 1991–2020 | weekly | 11 | not used | 46 | 624 | 2 |

The verification reference is the Climate Hazards Infrared Precipitation with Stations data set, version 3 (CHIRPS v3; Funk et al., 2015, 2026), daily at 0.05° for 1981–2026, averaged to 1.5°, 0.5° and 0.25°. Because CHIRPS blends satellite estimates with gauges whose density over Mexico varies in time, the main results were repeated with the gauge-only CPC Unified analysis (Xie et al., 2007; Chen et al., 2008). Regional weekly anomalies of the two data sets correlate at 0.81–0.87, and CPC is 2–17% drier depending on the region.

ERA5 (Hersbach et al., 2020) fields for 1981–2026 at 2.5° (0–80°N, 100°E–20°W) were used to build initial-state circulation predictors from 500- and 200-hPa height and wind, to derive indices of the Caribbean low-level jet (925 hPa) and the stratospheric polar vortex (10 hPa), and to classify target periods by the circulation that occurred. Weekly sea-surface temperature indices of the Niño regions (Niño 1+2, 3, 3.4 and 4), slow ocean indices, PNA, AO, NAO, QBO and an OLR-based MJO index (Kiladis et al., 2014) were compiled with their release lags, so that a predictor is used on an issue date only if it had been published by then. Monthly forecasts from three systems of the North American Multi-Model Ensemble (Kirtman et al., 2014) served as a seasonal benchmark and as a candidate predictor. Details are given in Appendices S1 and S3.

# 3. Methods

## 3.1 Regions and operational protocol

Regions were obtained by Ward clustering (Ward, 1963) with a spatial-contiguity constraint, applied to the leading principal components of standardized weekly CHIRPS anomalies on the 0.5° grid (1981–2025). Nine regions were retained on the basis of the stability of the partition between even and odd years and of the size of the smallest region (Fig. 1a; Appendix S2; Fig. S1). The CHIRPS record used for the partition extends into the independent period, but the partition uses observed rainfall only. Regional series are area-weighted means of the 1.5° cells.

Forecasts are issued on every Monday and Thursday of 2005–2016 (N = 1,237). For issue date $t$ and model $m$ with publication delay $d_m$ (Table 1), the run used is the most recent one initialized on or before $t - d_m$; a run older than 16 days is treated as missing. Target periods are counted from the issue date: week 1 (days 1–7), week 2 (8–14), week 3 (15–21), week 4 (22–28), weeks 3–4 (15–28) and other periods of 7 to 30 days (Fig. 1b). Hindcast start dates are sparser than real-time ones for UKMO, KMA and GEFSv12, so the run used in the hindcast is older than it would be in operations and the hindcast estimate is conservative for those systems.

## 3.2 Calibration and combination

The calibration is a model output statistics regression (Glahn and Lowry, 1972) trained on hindcasts (Hamill et al., 2004, 2006; Vannitsem et al., 2021). Let $P_{r,w}(t)$ be the observed precipitation accumulated over target period $w$ in region $r$ for issue date $t$, and $\overline{F}_{m,r,w}(t)$ the ensemble-mean accumulation of model $m$ over the same days. Both are square-root transformed,

$$y_{r,w}(t) = \sqrt{P_{r,w}(t)}, \qquad x_{m,r,w}(t) = \sqrt{\overline{F}_{m,r,w}(t)}. \tag{1}$$

which stabilizes the variance and brings regional weekly totals close to symmetry (e.g. Sloughter et al., 2007). A separate regression is fitted for each region and target period, and the indices $r$ and $w$ are omitted hereafter. The predictive mean is linear in the seasonal cycle and in the $M$ models,

$$\mu(t) = \beta_0 + \sum_{j=1}^{p} \beta_j \, z_j(t), \qquad z_j(t) = \frac{u_j(t) - \overline{u}_j}{s_j}, \qquad \mathbf{u}(t)$$

$$= \left[ \sin\frac{2\pi D(t)}{365.25}, \; \cos\frac{2\pi D(t)}{365.25}, \; x_1(t), \ldots, x_M(t) \right], \qquad (2)$$

where $D(t)$ is the day of year, $p = M + 2$, and $\overline{u}_j$ and $s_j$ are the mean and standard deviation of predictor $j$ in the training sample $\mathcal{T}$. The coefficients minimize the penalized sum of squares of ridge regression (Hoerl and Kennard, 1970), with an unpenalized intercept,

$$\left(\hat{\beta}_0, \widehat{\boldsymbol{\beta}}\right) = \underset{\beta_0, \boldsymbol{\beta}}{\operatorname{argmin}} \sum_{t \in \mathcal{T}} \left[ y(t) - \beta_0 - \boldsymbol{\beta}^{\mathrm{T}} \mathbf{z}(t) \right]^2 + \lambda \|\boldsymbol{\beta}\|_2^2, \qquad (3)$$

whose solution, with $\mathbf{Z}$ the $n \times p$ matrix of standardized predictors and $\mathbf{y}$ the vector of the $n$ training observations, is

$$\hat{\beta}_0 = \overline{y}, \qquad \widehat{\boldsymbol{\beta}} = (\mathbf{Z}^{\mathrm{T}}\mathbf{Z} + \lambda \mathbf{I})^{-1} \mathbf{Z}^{\mathrm{T}} (\mathbf{y} - \overline{y}\, \mathbf{1}). \qquad (4)$$

The penalty $\lambda$ is selected among nine values spaced logarithmically between 1 and $10^4$ by minimizing the leave-one-out squared error within the training sample, which for a linear smoother is available in closed form (Golub et al., 1979; Hastie et al., 2009; Appendix S6). The fit is local in season. One regression is fitted for each calendar month of the issue date, and $\mathcal{T}$ contains the issue dates whose calendar day lies within ±45 days, measured around the year, of the middle of that month, about a quarter of the available dates. The two harmonics absorb the seasonal cycle that remains inside that window, and the model coefficients act on departures from it.

With $M = 1$, equations (2)–(4) define the calibrated version of one system, and in particular calibrated ECMWF, the benchmark of this study. If the seasonal terms are set aside and the penalty is negligible, they reduce to the simple regression

$$\mu(t) = \overline{y} + r\,\frac{s_y}{s_x}\,[x(t) - \overline{x}], \qquad \sigma^2 = (1 - r^2)s_y^2, \qquad (5)$$

where $r$ is the correlation between ensemble mean and observation in the training sample and $\sigma^2$ the residual variance. The regression removes the unconditional and the conditional bias, so that the mean-square skill score of the calibrated forecast equals $r^2$ (Murphy, 1988). The predicted anomaly is damped in proportion to the skill, which keeps the probabilities reliable at long leads. Equation (5) is the Gaussian regression used to recalibrate seasonal ensembles (Kharin and Zwiers, 2003; Weigel et al., 2009), a homoscedastic case of non-homogeneous Gaussian regression (Gneiting et al., 2005); the ensemble spread was not used because hindcast ensembles of 4 to 11 members estimate it poorly. The slope in equation (5) depends on the size of the ensemble from which $x$ is computed, a dependence examined in section 3.5.

With $M = 5$, equation (2) is a stacked regression (Wolpert, 1992; Breiman, 1996) in the tradition of the multi-model superensemble (Krishnamurti et al., 1999) and is referred to as the blend. The ridge penalty stabilizes the coefficients of the collinear ensemble means (DelSole, 2007; Peña and van den Dool, 2008). The coefficients are free in sign and sum, so that the regression calibrates and combines in one step. Without model terms, equation (2) is the seasonal-cycle reference, with mean $\mu^{\mathrm{c}}$. An equal-weight forecast, $\mu_{\mathrm{EW}} = \mu^{\mathrm{c}} + M^{-1} \sum_m (\mu_m - \mu^{\mathrm{c}})$, with $\mu_m$ the mean of calibrated model $m$, was also evaluated.

The predictive distribution is Gaussian in the transformed variable,

$$y(t) \sim \mathcal{N}(\mu(t),\, \sigma^2), \qquad \sigma^2 = \frac{1}{n-p-1} \sum_{t \in \mathcal{T}} [y(t) - \mu(t)]^2 . \tag{6}$$

and probabilities and quantiles of the accumulation follow from the monotonic transformation,

$$\Pr[P \le c] = \Phi\left(\frac{\sqrt{c} - \mu}{\sigma}\right), \qquad P_\alpha = [\max(0,\ \mu + \sigma\, \Phi^{-1}(\alpha))]^2, \tag{7}$$

with $\Phi$ the standard normal distribution function and $P_\alpha$ the quantile of probability $\alpha$. When probabilities and quantiles of the accumulation are issued, the mass that the Gaussian places below zero is assigned to a dry period, which amounts to censoring at zero. Event thresholds (tercile boundaries and extreme percentiles) are estimated from the training sample. All scores are computed in the transformed variable, in which the regression is fitted and the errors are close to homoscedastic; scores in millimetres would give most of the weight to the wettest regions and seasons.

In the hindcast, each cross-validation fold withholds one calendar month of one year. The training sample comprises issue dates from the other years within ±45 days of the mean calendar day of the fold and more than 60 days away, in absolute time, from any withheld date. All quantities estimated from data (standardization, ridge penalty, residual variance, event thresholds and any additional predictors) are computed within the training sample.

### 3.3 Verification and statistical inference

Deterministic skill is measured by the anomaly correlation coefficient (ACC) between predicted and observed departures from the cross-validated seasonal-cycle reference,

$$\mathrm{ACC} = \frac{\sum_t [\mu(t) - \mu^{\mathrm{c}}(t)]\,[y(t) - \mu^{\mathrm{c}}(t)]}{\sqrt{\sum_t [\mu(t) - \mu^{\mathrm{c}}(t)]^2 \, \sum_t [y(t) - \mu^{\mathrm{c}}(t)]^2}}, \qquad (8)$$

after removing the sample means. Probabilistic skill is measured with the continuous ranked probability score, a strictly proper score (Gneiting and Raftery, 2007) that for the Gaussian predictive distribution has the closed form (Gneiting et al., 2005)

$$\mathrm{CRPS}(\mu, \sigma; y) = \sigma \left[ z(2\Phi(z) - 1) + 2\varphi(z) - \frac{1}{\sqrt{\pi}} \right], \qquad z = \frac{y - \mu}{\sigma}, \qquad (9)$$

and with the corresponding skill score relative to the seasonal-cycle reference,

$$\mathrm{CRPSS} = 1 - \frac{\overline{\mathrm{CRPS}}}{\overline{\mathrm{CRPS}}_{\mathrm{c}}}. \qquad (10)$$

Equation (9) is the score of the uncensored Gaussian, the one fixed in the design of section 3.5. Since the observations are non-negative, the censored distribution that equation (7) issues has a lower CRPS, by a term that is appreciable only where $\mu/\sigma$ is small; the sensitivity of the main results to this choice is reported in section 4.4. The reference is itself a fitted model that knows the time of year within the ±45-day window and is stricter than a fixed climatological frequency. Event forecasts are verified with the Brier skill score against the same reference.

Raw ensembles (section 4.1) are verified at their initialization dates with the ACC of the ensemble mean, the ratio of ensemble spread to the root-mean-square error of the ensemble mean, and the fair CRPS (Ferro, 2014) of the bias-corrected members, referred to a climatological ensemble of training observations scored in the same way (Appendix S6).

Differences between two forecasts in the hindcast are tested with a paired bootstrap that resamples whole years (2,000 replicates), which preserves the serial dependence of issue dates three or four days apart and of overlapping target periods. The independent period has too few years for this, and the bootstrap resamples blocks defined by the calendar month of the issue date (72 year-month blocks, 1,000 replicates; Künsch, 1989; Wilks, 1997); results with three-month blocks are given as a sensitivity test. Results are given as the difference of the regional-mean score, a 90% interval and a one-sided p-value. Where a result is examined over the 36 combinations of region and season, two-sided p-values are used and the false discovery rate is controlled at 10% (Benjamini and Hochberg, 1995; Wilks, 2016).

### 3.4 Further diagnostics

Equation (2) was refitted for target periods of 7 to 30 days. To examine selective issuance, forecasts were ranked by the magnitude of the predicted anomaly, $|\mu - \mu^{\mathrm{c}}|$, divided by its standard deviation in the hindcast for each region and target period, with all months pooled. Quartile boundaries were taken from other years in the cross-validation and from the whole hindcast in the independent test, and the forecasts were verified separately by quartile. For state-level products, observed state means were computed from CHIRPS at 0.25° for the 32 federal entities, with model predictors weighted by the fraction of each state in each 1.5° cell. Exploratory diagnostics for 30-day totals, the midsummer drought, wet and dry extremes and relative economic value are described in Appendix S7.

### 3.5 Independent test and analysis of ensemble size

The retrospective results rest on cross-validation over 12 years and on many comparisons made with the same data. To guard against the resulting selection effects, the design of a test on the real-time forecasts of October 2020–September 2026 was fixed in a dated project record before any score was computed on them (Appendix S4). The record was kept on the project server and was not registered externally. The blend is equation (2) with the five models that passed an inclusion rule set beforehand, by which a candidate is added to the base set only if the weeks 3–4 CRPSS of the blend increases with $p < 0.10$ in the 2005–2016 cross-validation. Coefficients are estimated from the full hindcast, with one regression per region, target period and calendar month of the issue date, and applied without modification to the real-time forecasts. The primary test is the difference in weeks 3–4 CRPSS between the blend and calibrated ECMWF, averaged over the nine regions, with a one-sided bootstrap over year-month blocks at the 5% level, and the hypothesis counts as supported only if the test is passed against both CHIRPS and the CPC analysis. If a model is unavailable for an issue date and target period, the blend is replaced by the same regression fitted on the available models, and results restricted to complete cases are given as a sensitivity test. The secondary analyses are the same comparison for week 2, the comparison with equal weights, the anomaly correlation, the 36 region–season combinations and four hypotheses (Appendix S4), of which the one retained here states that the upper quartile of signal strength, with boundaries taken from the hindcast, has a higher weeks 3–4 CRPSS than the rest. The test was run once, on 3 December 2026.

The remainder of this section describes an analysis that was formulated after the independent period had been examined, to explain a feature of its outcome (section 4.4). Its specification was written before any of its scores were computed (Appendix S5) and none of its elements was tuned on the independent period. It is exploratory.

For a given system, region and target period, let $x^{(n)}$ be the predictor of equation (1) computed from the mean of $n$ exchangeable members. In the usual statistical description of an ensemble (Kharin and Zwiers, 2003; Weigel et al., 2009; Siegert et al., 2016),

$$x^{(n)}(t) = s(t) + e^{(n)}(t), \qquad \mathrm{E}\left[e^{(n)}\right] = 0, \qquad \mathrm{Var}\left[e^{(n)}\right] = \frac{\tau^2}{n}, \qquad (11)$$

where $s$ is the predictor that an infinite ensemble would give, with variance $\sigma_s^2$, and $e^{(n)}$ is the sampling error of the finite ensemble mean, uncorrelated with $s$, with the observations and between systems. The $1/n$ scaling is exact for the mean accumulation and holds to first order for its square root. Then

$$\mathrm{Var}\left[x^{(n)}\right] = \sigma_s^2 + \frac{\tau^2}{n}, \qquad \mathrm{Cov}\left[x^{(n)}, y\right] = \mathrm{Cov}[s, y], \qquad (12)$$

and the correlation with the observations and the least-squares slope of equation (5) both depend on the ensemble size,

$$r(n) = r_\infty \sqrt{\kappa(n)}, \qquad b(n) = b_\infty \, \kappa(n), \qquad \kappa(n) = \frac{\sigma_s^2}{\sigma_s^2 + \tau^2/n}, \qquad (13)$$

where $r_\infty$ and $b_\infty$ are the values for an infinite ensemble. The factor $\kappa$ is the reliability ratio of measurement-error theory, and the reduction of the slope by sampling noise in the predictor is the attenuation, or regression dilution, of errors-in-variables regression (Fuller, 1987; Frost and Thompson, 2000; Carroll et al., 2006). A regression trained on $n_h$ hindcast members and applied to $n_r > n_h$ real-time members uses a slope that is too small and a residual variance that is too large, and the forecast is over-damped and underconfident. In a multi-model regression the relative weights are also distorted, against the systems whose ensembles grow most between hindcast and operations (here ECMWF, from 11 to 51 or 101 members, and ECCC, from 4 to 21) and in favour of those whose ensembles shrink (UKMO and KMA, from 7 to 4). Because the regression is fitted against observations, a difference between the signal-to-noise ratio of the model and that of the real world (Eade et al., 2014; Scaife and Smith, 2018) is absorbed by $b_\infty$ and does not affect the argument.

The noise fraction of the hindcast predictor, $\rho = 1 - \kappa(n_h)$, is estimated without observations from the variance of the difference between the means of two disjoint halves of the hindcast ensemble (Appendix S6). Let $\mathbf{G} = \mathbf{Z}^{\mathrm{T}}\mathbf{Z}/n$ and $\mathbf{c} = \mathbf{Z}^{\mathrm{T}}(\mathbf{y} - \overline{y}\mathbf{1})/n$, so that equation (4) reads $\widehat{\boldsymbol{\beta}} = (\mathbf{G} + \lambda n^{-1}\mathbf{I})^{-1}\mathbf{c}$. By equation (12), a change of ensemble size leaves $\mathbf{c}$ unchanged and alters only the diagonal of the second-moment matrix of the predictors. In the standardized units of the hindcast, the matrix expected in operations is

$$\mathbf{G}_r = \mathbf{G} - \boldsymbol{\Delta}, \qquad \boldsymbol{\Delta} = \mathrm{diag}(0, 0, \delta_1, \ldots, \delta_M), \qquad \delta_m = \rho_m \left(1 - \frac{n_{h,m}}{n_{r,m}}\right), \tag{14}$$

with zeros for the two seasonal harmonics and $n_{r,m}$ the size of the real-time ensemble of system $m$, known at issue time. The coefficients and the predictive variance appropriate to the operational ensembles are

$$\widehat{\boldsymbol{\beta}}_c = \left(\mathbf{G} - \boldsymbol{\Delta} + \frac{\lambda}{n}\mathbf{I}\right)^{-1} \mathbf{c}, \qquad \sigma_c^2 = \frac{n}{n - p - 1}\left[s_y^2 - 2\,\widehat{\boldsymbol{\beta}}_c^{\mathrm{T}}\mathbf{c} + \widehat{\boldsymbol{\beta}}_c^{\mathrm{T}}(\mathbf{G} - \boldsymbol{\Delta})\widehat{\boldsymbol{\beta}}_c\right], \tag{15}$$

which is the moment estimator for a regression with known error variance in the predictors (Fuller, 1987), with the ridge penalty selected for the uncorrected problem. For $n_r = n_h$ the correction vanishes and equations (4) and (6) are recovered, for $n_r \to \infty$ it is the classical correction for attenuation, and for $n_r < n_h$ the $\delta_m$ are negative and the coefficients shrink further. Two numerical safeguards fixed in advance are described in Appendix S6.

Equations (14)–(15) were applied to ECMWF alone and to the five-model regression; the results are referred to as size-aware ECMWF and the size-aware blend. As a diagnostic that requires no model of the noise, the frozen regressions were also run with every ensemble truncated to the same size in training and in application (ECMWF 11, GEFSv12 11, ECCC 4, UKMO 4, KMA 4), which removes the mismatch at the cost of discarding members. Two rules for choosing between the blend and calibrated ECMWF by region, season and period were also examined (Appendix S5).

# 4. Results

## 4.1 Individual systems

Figure 2 maps the anomaly correlation of the raw ensemble means on the common period, at their own initialization dates, and Fig. 3 summarizes the regional scores (lead-time curves for the six systems are given in Fig. S11 and Table S2). ECMWF leads at every lead time, with a regional-mean ACC of 0.84, 0.55 and 0.36 for week 1, week 2 and weeks 3–4. GEFSv12 is close in week 1 (0.82) and falls behind afterwards (0.46 and 0.28). UKMO and KMA, which share the GloSea system, are indistinguishable from each other (0.77–0.78, 0.43–0.44 and 0.32) and rank second at weeks 3–4. ECCC attains 0.76, 0.40 and 0.23, and HMCR 0.50, 0.21 and 0.21. The ensemble mean of the best system therefore explains about 70% of the variance of regional weekly rainfall in week 1, 30% in week 2 and 13% at weeks 3–4.

The maps share one pattern across the five systems. In week 2 skill is present over the whole country and is highest over the centre and south. At weeks 3–4 it contracts to the Pacific slope and the south, from Jalisco to Chiapas, and falls to 0.2 or less over the Baja California peninsula, the northern plateau and the northeast (Fig. 2f–j). The systems differ in level more than in pattern, which indicates that they draw on the same sources of predictability. The southern maximum lies where rainfall responds to large-scale tropical forcing. ENSO displaces the eastern Pacific intertropical convergence zone and modulates the Caribbean low-level jet and the moisture flux onto the Pacific and Gulf slopes (Magaña et al., 2003; Muñoz et al., 2008), and these anomalies persist for weeks, so that part of the weeks 3–4 forecast there is a boundary-forced problem. The northern minimum corresponds to regimes in which the weekly total is set by a few convective events in a dry climate.

The spread among the 36 region–season combinations is as large as the difference between systems (Fig. 3a). At weeks 3–4 the ACC of ECMWF, UKMO and KMA reaches 0.55–0.64 in summer over the South, Southern Gulf–Chiapas and Central Pacific regions and is lowest over the Northern Plateau in summer and Yucatán in spring (Fig. S2). GEFSv12 is the best system in winter over the Arid Northwest–Baja and Sierra Madre Occidental regions (0.42–0.48), where rainfall arrives with Pacific troughs and the subtropical jet. Differences of this kind between systems are what a multi-model combination can exploit. Most systems are more skilful when El Niño or La Niña conditions prevail at initialization (Fig. S3), as expected if ENSO is the leading source of sub-seasonal predictability over the country.

The systems differ more in bias and dispersion than in the correlation of their ensemble means. ECMWF is nearly unbiased and well dispersed after week 1; GEFSv12 is wet-biased (12–20%) and overdispersive; the two GloSea systems are wet-biased (5–14%) and underdispersive in weeks 1–2 (Fig. 3c). The consequence for the probabilities is shown in Fig. 3b, which compares the fair CRPSS of the bias-corrected members with the value that a reliable Gaussian forecast of the same correlation would attain (section 4.2). ECMWF and ECCC lie on or above that curve. GEFSv12, UKMO and KMA lie below it and, where the correlation is under about 0.35, mostly below zero, so that at weeks 3–4 their fair CRPSS is between −0.01 and 0.02 despite ACC values of 0.28–0.32. The ensemble-mean correlation indicates how much information a calibration can recover, whereas the fair CRPSS describes the probabilities as they are distributed. In practice, tercile probabilities obtained by counting the raw members of these three systems are no better than climatology at weeks 3–4, even though the ensemble means have skill. Raw upper-tercile probabilities are overconfident in all systems (Fig. S4).

## 4.2 Multi-model blend in the hindcast

The publication delay lowers the skill of every system, mostly in the first two weeks. For calibrated ECMWF, the change from verification at initialization to the operational protocol reduces the ACC from 0.82 to 0.75 in week 1 and from 0.55 to 0.46 in week 2, and only from 0.38 to 0.36 for weeks 3–4. UKMO, released eight days after initialization, drops to 0.35 in week 1 and retains 0.30 for weeks 3–4 (Fig. 4a). The loss is the error growth of the additional days of integration, about 0.03 of week-1 correlation per day for ECMWF, and it is small at weeks 3–4, when the remaining skill comes from slower components of the system. In weeks 1 and 2 the dissemination delay therefore accounts for a large part of the difference between the skill of a system and the skill that reaches the user.

Under the operational protocol the five-model blend outperforms calibrated ECMWF in every target period (Fig. 4a,b; Table 2). The ACC gain is 0.021 in week 1, 0.030 in week 2 and 0.057 for weeks 3–4, and the weeks 3–4 CRPSS rises by one third, from 0.075 to 0.100 ($p \leq 0.001$ in all cases). The gain is present in 33 of the 36 region–season combinations for the ACC (Fig. 4c,d). It is largest in winter (mean ACC gain 0.12), when ECMWF is weakest and GEFSv12 and the GloSea systems contribute most, and smallest in autumn (0.02).

**Table 2.** Regional-mean skill under the operational protocol, 2005–2016 ($N = 1,237$ issue dates). Differences are blend minus calibrated ECMWF with 90% bootstrap intervals; all are significant at $p \leq 0.001$.

| | Week 1 | Week 2 | Week 3 | Week 4 | Weeks 3–4 |
|---|---|---|---|---|---|
| ACC, calibrated ECMWF | 0.749 | 0.464 | 0.312 | 0.248 | 0.360 |
| ACC, equal weights | 0.757 | 0.487 | 0.357 | 0.301 | 0.416 |
| ACC, blend | 0.770 | 0.494 | 0.361 | 0.302 | 0.418 |
| ΔACC | 0.021 [0.014, | 0.030 [0.016, | 0.049 [0.033, | 0.055 [0.033, | 0.057 [0.035, |

| | Week 1 | Week 2 | Week 3 | Week 4 | Weeks 3–4 |
|---|---|---|---|---|---|
| | 0.028] | 0.044] | 0.066] | 0.071] | 0.079] |
| CRPSS, calibrated ECMWF | 0.340 | 0.119 | 0.054 | 0.034 | 0.075 |
| CRPSS, equal weights | 0.297 | 0.104 | 0.054 | 0.038 | 0.081 |
| CRPSS, blend | 0.364 | 0.137 | 0.073 | 0.051 | 0.100 |
| ΔCRPSS | 0.024 [0.016, 0.031] | 0.018 [0.012, 0.024] | 0.019 [0.011, 0.026] | 0.017 [0.010, 0.023] | 0.025 [0.014, 0.034] |

The two scores of Table 2 are linked. For a reliable Gaussian forecast whose mean explains a fraction $\mathrm{ACC}^2$ of the variance, the predictive standard deviation is $(1 - \mathrm{ACC}^2)^{1/2}$ times the climatological one and, by equation (9), the CRPSS equals $1 - (1 - \mathrm{ACC}^2)^{1/2}$. The correlations of the blend give 0.36, 0.13 and 0.09 for week 1, week 2 and weeks 3–4, against 0.364, 0.137 and 0.100 obtained, so the cross-validated distributions deliver the probabilistic skill that their correlation permits. This relation is used below as a diagnostic, since a forecast whose CRPSS falls short of it is misscaled. The relative gain of the blend grows with lead time, from 3% of the ECMWF correlation in week 1 to 16% at weeks 3–4, in step with the share of sampling noise in the hindcast ensemble means (section 4.4). Part of what the additional systems supply at long leads is thus a larger effective ensemble, since the five hindcast ensembles together hold 40 members against 11 for ECMWF.

At weeks 3–4 the equal-weight average of the calibrated models has the same ACC as the stacked blend (0.416; difference 0.002, $p = 0.35$), but its CRPSS is 0.019 lower ($p = 0.007$) and below the 0.09 that its correlation permits, and in weeks 1 and 2 it is below that of ECMWF alone. Pooling the systems accounts for the gain in correlation. The gain in CRPSS also requires the pooled anomaly to be rescaled, which the regression does; an average of anomalies that were damped one by one remains too weak.

The addition of KMA to ECMWF, GEFSv12, ECCC and UKMO raises the weeks 3–4 CRPSS by 0.0031 ($p = 0.012$), and KMA was retained under the rule of section 3.5. KMA runs the same model as UKMO and is published six days earlier, so its contribution is one of timeliness. HMCR changes the score by 0.0004 ($p = 0.33$) and was left out (Table S3). The returns diminish quickly: removing ECCC, UKMO or GEFSv12 one at a time from a four-model set lowers the weeks 3–4 ACC by 0.005 to 0.014, and removing ECMWF by 0.030. This is consistent with systems that share most of their predictable signal. Once KMA is in the blend, UKMO adds nothing at weeks 3–4 (CRPSS difference −0.0004, 90% interval −0.0028 to 0.0017), so a service could run four streams at no cost in skill; UKMO was kept because the design had fixed it in the base set.

The gain does not depend on the observational reference, the number of regions, linear trends or the composition of the Arid Northwest–Baja region (Table S5). Training with four randomly chosen years instead of eleven lowers the weeks 3–4 CRPSS of the blend from 0.101 to 0.095 and leaves its advantage over ECMWF unchanged (Fig. S6). The regression can therefore be re-estimated from a few years of forecasts after a model upgrade.

Several additions to equation (2) were tested with the same folds, each against a control in which the added predictor is taken from a different year (Appendix S3; Table S4), and none improved the regional-mean skill. Weekly Niño 3.4 leaves the weeks 3–4 ACC unchanged (0.415 against 0.418), and weights that depend on the ENSO state are worse than fixed weights (0.376) and no better than their control. NMME anomalies, slow ocean indices, the MJO index, recent observed rainfall, initial-state circulation predictors and automatic selection among candidate groups are neutral or harmful, and neither elastic-net selection nor gradient-boosted trees improved on an index-only model based on weekly Niño 3.4. The coupled models already carry the ENSO signal that the indices represent, little residual variance is left for further predictors, and each additional coefficient adds an estimation error larger than the information gained. For Mexico, the statistical part of a hybrid system is therefore useful for calibrating and weighting the dynamical forecasts.

Longer target periods are more predictable (Fig. S12a). A three-week total for days 8–28 has an ACC of 0.51 and a CRPSS of 0.155, similar to week 2 alone (0.50 and 0.138) and half as large again as the CRPSS of weeks 3–4. Averaging over a longer period removes synoptic variability faster than it removes the slowly varying signal (Zhu et al., 2014), and it gives a forecast of the three weeks that follow the first one with the skill of week 2.

The skill at weeks 3–4 is carried by a minority of forecasts (Fig. S12b,c), a property described as forecasts of opportunity (Mariotti et al., 2020). By quartile of predicted signal strength, from weakest to strongest, the CRPSS is 0.008, 0.031, 0.091 and 0.225, and the anomaly sign is correct in 53, 60, 68 and 79% of cases. Some stratification follows by construction, because in a regression forecast a large standardized anomaly implies a predictive distribution far from the reference. The monotonic increase of the hit rate shows nonetheless that the magnitude of the predicted signal carries information about the reliability of the individual forecast, available when it is issued.

## 4.3 State-level and other products

Averaged over the 32 states, the ACC of the blend is 0.37 for weeks 3–4 and 0.46 for days 8–28, against 0.42 and 0.51 for the nine regions (Fig. 5). The blend improves on calibrated ECMWF in 31 states (Table S6). Skill is highest in Nayarit, Guerrero, Chiapas, Jalisco and Oaxaca (0.48–0.52 for weeks 3–4) and lowest in Baja California (0.14) and Yucatán (0.25). For individual 0.5° cells the median ACC of a calibrated blend is 0.26 at weeks 3–4 (Fig. S5). At these leads the predictable signal has a spatial scale of several hundred kilometres. Disaggregation adds local variance that is not predictable, and most of the regional skill is retained only down to about the size of a state.

Three further diagnostics are exploratory and are reported in Appendix S7. For 30-day totals the blend attains a regional-mean ACC of 0.62, against 0.38 for the most recent NMME issue calibrated in the same way (Fig. S15), as expected if the first month of a seasonal outlook is largely an initial-value problem. Rainfall two to four weeks ahead is more predictable during the midsummer drought than before or after it in the regions where it occurs (ACC 0.54 against 0.40 and 0.32; Fig. S14). Dry weeks are more predictable than wet weeks beyond week 1, with Brier skill scores of 0.10 and 0.055 at weeks 3–4 (Figs S8 and S13). These results come from the hindcast and were not part of the independent test.

### 4.4 Independent period

The frozen design was applied to 622 issue dates between 15 October 2020 and 28 September 2026. ECMWF, GEFSv12 and KMA were available for all of them and UKMO for 619. ECCC was available on every issue date for weeks 1 to 3, but until June 2024 its ensemble started once a week and reached 32 days, so that it covered week 4 and weeks 3–4 on 430 dates only. The five systems were therefore available in 99.5% of the cases for weeks 1 to 3 and in 69% for week 4 and weeks 3–4, or 87% over the five target periods. The fallback regression was used in the remainder, which includes 31% of the cases of the primary test.

The blend attains a regional-mean anomaly correlation of 0.77 in week 1, 0.54 in week 2 and 0.47 for weeks 3–4 against CHIRPS, with CRPSS values of 0.36, 0.16 and 0.125 (Table 3; Fig.

6a). Against the CPC analysis the correlations are 0.79, 0.54 and 0.41 and the CRPSS values 0.40, 0.16 and 0.10. These figures equal or exceed the cross-validated hindcast estimates of Table 2. Calibrated ECMWF improved more, from 0.36 to 0.48 for weeks 3–4. Three differences between the two periods act in this direction. Operational ensembles are larger; operational start dates are denser, so that the run used is younger; and the six years include a prolonged La Niña and a strong El Niño. The first of these is quantified below. For an operational service the consequence is that skill estimated from hindcasts of about ten members understates what the operational systems deliver beyond week 2.

In the primary test against CHIRPS, the weeks 3–4 CRPSS of the blend exceeds that of calibrated ECMWF by 0.019 (90% interval 0.007 to 0.032, $p = 0.005$), and by 0.014 ($p = 0.038$) for complete cases. Against the CPC analysis the difference is 0.011 ($-0.001$ to 0.023, $p = 0.065$), and 0.008 ($p = 0.17$) for complete cases (Fig. 6b). The effect has the expected sign against both references, but the test is passed against one only. Under the criterion fixed in advance, the hypothesis that the blend improves the weeks 3–4 probabilistic skill of calibrated ECMWF is not confirmed. The two intervals overlap over most of their length, and the estimates differ by 0.008, which is of the order of the uncertainty that the choice of observational analysis introduces in a regional CRPSS. Six years of twice-weekly forecasts are enough to establish the level of skill. They are too few to resolve a difference of 0.01 to 0.02 in CRPSS between two calibrated forecasts. Two sensitivity tests made afterwards do not alter this reading (Table S10). With three-month blocks in the bootstrap the intervals widen slightly ($p = 0.035$ against CHIRPS and 0.091 against CPC). With the CRPS of the censored distribution in place of equation (9), the differences become 0.020 and 0.014 ($p = 0.009$ and 0.040); the score fixed in advance was the uncensored one, and the outcome of the test stands as stated.

In weeks 1 and 2 the blend improves on calibrated ECMWF against both references (0.032 and 0.031 in week 1; 0.023 and 0.018 in week 2; $p = 0.001$), and it improves on the equal-weight combination in every target period. The anomaly correlation behaves differently from the CRPSS. The blend has the higher correlation in week 1 (difference 0.022, $p = 0.001$) and the lower one in week 4 (−0.031, 90% interval −0.058 to −0.003) and weeks 3–4 (−0.017; −0.023 against CPC). The diagnostic relation of section 4.2 locates the reason. A reliable forecast with the weeks 3–4 correlation of calibrated ECMWF (0.482) would have a CRPSS of 0.124, and the frozen calibration delivered 0.107; the blend, with a correlation of 0.465, delivered 0.125. The advantage of the blend in CRPSS therefore came from better-scaled predictive distributions and not from a better ranking of the anomalies, which suggests that the calibration of ECMWF was no longer appropriate for the operational ensembles. None of the three variants proposed in advance improved the blend (Table S8).

**Table 3.** Regional-mean skill in the independent period, October 2020–September 2026 (622 issue dates), with coefficients estimated from the 2005–2016 hindcast. Differences are blend minus calibrated ECMWF with 90% intervals from a bootstrap over 72 year-month blocks. The pre-specified primary test is the difference in CRPSS for weeks 3–4: $p = 0.005$ against CHIRPS and $p = 0.065$ against CPC in the single pre-specified run; repetitions of the bootstrap with other random seeds gave p between 0.005 and 0.011 and between 0.065 and 0.073.

| | Week 1 | Week 2 | Week 3 | Week 4 | Weeks 3–4 |
|---|---|---|---|---|---|
| *Against CHIRPS v3* | | | | | |
| ACC, calibrated ECMWF | 0.748 | 0.531 | 0.424 | 0.370 | 0.482 |
| ACC, equal weights | 0.769 | 0.538 | 0.406 | 0.341 | 0.460 |
| ACC, blend | 0.770 | 0.543 | 0.403 | 0.339 | 0.465 |
| ΔACC | 0.022 [0.014, 0.030] | 0.012 [−0.004, 0.028] | −0.020 [−0.040, 0.000] | −0.031 [−0.058, −0.003] | −0.017 [−0.043, 0.010] |
| CRPSS, calibrated ECMWF | 0.329 | 0.138 | 0.077 | 0.056 | 0.107 |
| CRPSS, equal weights | 0.315 | 0.119 | 0.063 | 0.047 | 0.092 |
| CRPSS, blend | 0.361 | 0.161 | 0.090 | 0.068 | 0.125 |
| ΔCRPSS | 0.032 [0.023, 0.041] | 0.023 [0.013, 0.033] | 0.012 [0.003, 0.021] | 0.011 [0.003, 0.020] | 0.019 [0.007, 0.032] |
| *Against CPC Unified* | | | | | |
| ACC, calibrated ECMWF | 0.769 | 0.531 | 0.377 | 0.332 | 0.435 |

| | Week 1 | Week 2 | Week 3 | Week 4 | Weeks 3–4 |
|---|---|---|---|---|---|
| ACC, equal weights | 0.776 | 0.527 | 0.356 | 0.291 | 0.396 |
| ACC, blend | 0.785 | 0.538 | 0.358 | 0.310 | 0.412 |
| ΔACC | 0.016 [0.009, 0.024] | 0.007 [−0.007, 0.020] | −0.018 [−0.043, 0.008] | −0.022 [−0.050, 0.007] | −0.023 [−0.049, 0.004] |
| CRPSS, calibrated ECMWF | 0.365 | 0.143 | 0.066 | 0.048 | 0.091 |
| CRPSS, equal weights | 0.336 | 0.117 | 0.053 | 0.038 | 0.075 |
| CRPSS, blend | 0.396 | 0.161 | 0.075 | 0.057 | 0.102 |
| ΔCRPSS | 0.031 [0.022, 0.040] | 0.018 [0.009, 0.026] | 0.009 [0.001, 0.017] | 0.009 [0.001, 0.018] | 0.011 [−0.001, 0.023] |

The weeks 3–4 gain is confined to winter and spring (Fig. 6c,d). Averaged over the regions, the CRPSS difference is 0.045 in December–February and 0.039 in March–May against CHIRPS, and 0.017 and 0.033 against CPC; in summer and autumn it lies between −0.004 and 0.005. With the false discovery rate controlled at 10%, four of the 36 region–season combinations favour the blend against CHIRPS and none favours ECMWF; against CPC, seven favour the blend and one favours ECMWF. The seasons and regions of the gain are those in which extratropical circulation controls rainfall and in which GEFSv12 and the GloSea systems complement ECMWF in the hindcast. By contrast, in the summer of the tropical south, where ECMWF is strongest, the other systems add nothing.

The hypothesis on signal strength was confirmed against both references (Fig. 6e,f). With quartile boundaries taken from the hindcast, the weeks 3–4 CRPSS of the blend increases from the weakest to the strongest quartile as 0.014, 0.049, 0.118 and 0.264 against CHIRPS and 0.011, 0.042, 0.090 and 0.207 against CPC, and the sign of the anomaly is correct in 55, 64, 70 and 80% of cases (57, 63, 70 and 76%). The strongest quartile exceeds the mean of the other three by 0.204 and 0.159 ($p = 0.001$). In week 2 it reaches a CRPSS of 0.33 and the correct sign in 83% of cases. These values reproduce the hindcast stratification with thresholds that were never adjusted, and of all the results the confidence flag is the one most readily transferred to other regions and systems. In practice, it separates at issue time the weeks 3–4 forecasts that verify about as well as a week-2 forecast from those that carry no information. The quartile boundaries pool all months, so the strongest quartile holds more summer cases than spring ones (32% against 15% of the cases of each season). The ordering nevertheless holds within every season, with hit rates of 75 to 84% in the strongest quartile, and the hit rates agree with the probabilities that the predictive distributions imply, which average 53, 59, 66 and 77% from the weakest to the strongest quartile (Table S11).

A gain in CRPSS accompanied by a loss in correlation is the behaviour expected from section 3.5 when a regression trained on small ensembles is applied to large ones, and the post hoc analysis supports this interpretation (Table 4; Fig. 7; Fig. S9). The noise fraction of the hindcast predictors is large at long leads. For weeks 3–4 its median is 0.19 for ECMWF, 0.21 for KMA, 0.22 for UKMO, 0.27 for GEFSv12 and 0.43 for ECCC, against 0.03 to 0.16 in week 1 (Table S9). It increases with lead time because the spread of the members grows towards its climatological value while the variance of the predictable signal decays, so that the mean of a small ensemble at weeks 3–4 is a noisy measurement of a weak signal. With a noise fraction of 0.19, equation (13) implies that the correlation of the ECMWF ensemble mean rises by 8 to 10% when the ensemble grows from 11 to 51 or 101 members. The measured effect is somewhat larger. With the real-time ensemble truncated to 11 members, calibrated ECMWF has a weeks 3–4 correlation of 0.42, against 0.48 with the full ensemble, a difference equal to the multi-model gain measured in the hindcast. The measured ratio of the two correlations, 1.14, has a 90% interval of 1.09 to 1.20 from the year-month block bootstrap, so the predicted increase lies at its lower edge. A median noise fraction may also understate the noise in the regions and seasons with the largest rainfall variance, which weigh most in the regional-mean correlation.

When all ensembles are truncated to the same size in training and in application, the blend recovers its hindcast behaviour. Its weeks 3–4 CRPSS exceeds that of ECMWF by 0.023 against CHIRPS ($p = 0.002$) and 0.018 against CPC ($p = 0.004$), and its correlation is higher by 0.024 and 0.019. The lower correlation of the frozen blend is therefore a consequence of the mismatch in ensemble size, and the other systems do carry information that complements ECMWF.

The size-aware calibration of equations (14)–(15) raises the weeks 3–4 CRPSS of ECMWF alone from 0.107 to 0.120 against CHIRPS ($p = 0.003$) and from 0.091 to 0.100 against CPC ($p = 0.03$), with no change in correlation, as expected from the rescaling of a single predictor. Region by region, for week 2 to weeks 3–4, the frozen calibration of ECMWF lies on average 0.019 below the CRPSS that its correlation permits, the size-aware calibration 0.009 below, and the frozen blend on it (Fig. 7a). For the blend the correction changes the CRPSS little (0.125 to 0.128 and 0.102 to 0.106) and raises the weeks 3–4 correlation from 0.465 to 0.472 and from 0.412 to 0.423. The size-aware blend exceeds size-aware ECMWF at weeks 3–4 by 0.008 against CHIRPS and 0.007 against CPC ($p = 0.15$ in both), and in week 2 by 0.016 ($p = 0.008$) and 0.011 ($p = 0.03$). About 60% of the weeks 3–4 advantage of the frozen blend against CHIRPS, and 40% against CPC, is therefore attributable to the calibration of ECMWF for its operational ensemble, which the blend achieved indirectly. By season, the size-aware blend keeps a weeks 3–4 advantage in winter and spring (0.020 to 0.031) and none in summer and autumn.

**Table 4.** Post hoc analysis of ensemble size in the independent period (section 3.5): regional-mean CRPSS and anomaly correlation for week 2 and weeks 3–4. Each cell gives the value against CHIRPS v3 and, after the slash, against CPC Unified. “Frozen” is the pre-specified recipe; “size-aware” applies equations (14)–(15); “equal sizes” truncates every ensemble to the same size in training and application

(ECMWF 11 members). In the difference rows, an asterisk marks a one-sided $p < 0.05$ (year-month block bootstrap).

| | CRPSS, week 2 | CRPSS, weeks 3–4 | ACC, week 2 | ACC, weeks 3–4 |
| --- | --- | --- | --- | --- |
| Calibrated ECMWF, frozen | 0.138 / 0.143 | 0.107 / 0.091 | 0.531 / 0.531 | 0.482 / 0.435 |
| Blend, frozen | 0.161 / 0.161 | 0.125 / 0.102 | 0.543 / 0.538 | 0.465 / 0.412 |
| ECMWF, size-aware | 0.143 / 0.147 | 0.120 / 0.100 | 0.531 / 0.530 | 0.482 / 0.434 |
| Blend, size-aware | 0.159 / 0.158 | 0.128 / 0.106 | 0.540 / 0.535 | 0.472 / 0.423 |
| ECMWF, 11 members | 0.123 / 0.130 | 0.095 / 0.079 | 0.496 / 0.498 | 0.422 / 0.379 |
| Blend, equal sizes | 0.155 / 0.156 | 0.118 / 0.096 | 0.530 / 0.524 | 0.446 / 0.398 |
| Blend − ECMWF, frozen | 0.023* / 0.018* | 0.019* / 0.011 | 0.012 / 0.007 | −0.017 / −0.023 |
| Blend − ECMWF, size-aware | 0.016* / 0.011* | 0.008 / 0.007 | 0.010 / 0.005 | −0.010 / −0.011 |
| Blend − ECMWF, equal sizes | 0.033* / 0.026* | 0.023* / 0.018* | 0.034* / 0.026* | 0.024 / 0.019 |
| ECMWF, size-aware − frozen | 0.005* / 0.004 | 0.014* / 0.008* | −0.001 / −0.001 | 0.000 / −0.001 |

The advantage of the blend also changed during the period (Fig. S9c,d). Before 27 June 2023, when ECMWF ran 51 members twice a week, the frozen blend exceeded calibrated ECMWF at weeks 3–4 by 0.039 against CHIRPS and 0.020 against CPC. Afterwards, with 101 members, daily starts and cycle 48r1, the difference was 0.003 and 0.005. The first sub-period coincided with the La Niña of 2020–2023, but in the hindcast, where a single model version covers all years, the blend gains under both La Niña (0.040) and El Niño (0.026). The upgrade of the leading system is thus a more likely reason for the recent loss of advantage than ENSO, although with about three years on each side the two cannot be separated.

Neither rule for choosing between the blend and ECMWF by region and season improved on the blend (Fig. S9a). The gain in the 36 region–season combinations of the hindcast is weakly related to the gain in the independent period, with a correlation of 0.36 at weeks 3–4 and 0.13 in week 2 against CHIRPS (Fig. 7b). Differences of a few hundredths between two calibrated forecasts in a single region and season are mostly sampling variability over 12 years, so that rules for switching between forecasts cannot be estimated reliably from the hindcast.

These results bear on how weeks 3–4 predictability is estimated. In a hindcast with about ten members per system, a fifth to two fifths of the variance of the ensemble-mean predictor is sampling noise, the skill of each system is understated, and the benefit of adding systems is overstated, because any further members reduce that noise. With ensembles of 50 to 100 members the single best system approaches the skill that its predictable signal allows, and the multi-model gain reduces to the complementary signal, which over Mexico is found in the extratropical seasons. The weeks 3–4 correlation of 0.47 to 0.48 obtained in the independent period by either forecast, equivalent to 22–23% of the variance of regional fortnightly rainfall, is the better estimate of what current systems deliver.

## 4.5 Distribution of skill by season and region

Figure 8 maps the weeks 3–4 anomaly correlation of the blend by season, for the 32 states in the hindcast and for the nine regions in the independent period (week 2 and days 8–28 in Fig. S10; regional values in Table S7). The two periods and the two observational references agree on the main features.

Skill is highest in summer over the Pacific slope and the south. In the hindcast the June–August correlation reaches 0.70 in Chiapas, 0.67 in Guerrero, 0.64 in Oaxaca and 0.63 in Jalisco, and in the independent period 0.72 in the Sierra Madre Occidental, 0.71 in Southern Gulf–Chiapas, 0.68 in the South and 0.67 in the Central Pacific region. The northeast has a summer minimum (0.02 in Coahuila and 0.13 in Nuevo León), where summer rainfall depends on a small number of convective and tropical events. In winter and spring the pattern reverses. The north and centre are then the more predictable part of the country (0.47–0.55 in Durango, Sinaloa, Nayarit, Nuevo León and Coahuila; 0.54–0.55 in the Central–Bajío region in the independent period), and the Gulf slope and the Yucatán Peninsula the less predictable (Yucatán 0.14 and Veracruz 0.21 in winter). Winter rainfall over the north and centre is controlled by the subtropical jet, whose position and strength respond to ENSO (Magaña et al., 2003), whereas winter rainfall on the Gulf slope is produced by individual cold-air outbreaks. Autumn has the lowest skill, and the autumn correlations of the Northern Plateau, Southern Gulf–Chiapas and Yucatán regions cannot be distinguished from zero. Autumn rainfall over the south and east is dominated by tropical cyclones and the first cold fronts, discrete events with little predictability at these leads.

A classification of target periods by the circulation that occurred shows which of these mechanisms the forecasts capture (Fig. S7). At weeks 3–4 the blend anticipates nearly all of the mean rainfall anomaly associated with a strong subtropical jet, a quarter of that associated with a trough over northern Mexico, a tenth of that associated with a weak monsoon ridge, and none of the summer anomaly associated with the MJO phase over the south and southeast, of which about 45% is anticipated in week 2. The MJO modulates summer rainfall in that region (Perdigón-Morales et al., 2019), and its teleconnections are too weak in most S2S models (Vitart, 2017). The skill that exists at weeks 3–4 therefore comes from the quasi-stationary, ENSO-related part of the circulation. The transient part, made of individual troughs, breaks of the monsoon ridge and the MJO, is predicted in week 2 and lost afterwards. The MJO signal over the southeast is the clearest example of predictability that the present systems do not deliver.

The state of ENSO at issue time has a smaller effect than the season. In the independent period the weeks 3–4 CRPSS of the blend is 0.156 under El Niño conditions, 0.110 under La Niña and 0.112 in neutral conditions, and it is the same in active and inactive phases of the MJO. For planning purposes, the season of the target period (Fig. 8) and the confidence flag of the individual forecast are therefore more informative than the phase of ENSO or of the MJO.

# 5. Discussion

The independent period confirmed the level of skill estimated from the hindcast, the advantage of the stacked blend over calibrated ECMWF in weeks 1 and 2 and over equal weighting at all leads, and the capacity of the signal strength to identify the forecasts with skill. It did not confirm the hindcast gain of 0.06 in weeks 3–4 anomaly correlation, and it supported the gain in CRPSS against one observational reference only. Had the evaluation stopped at the hindcast, the multi-model product would have been credited with a weeks 3–4 gain that the operational forecasts support only in part.

Most of the difference between the hindcast and the real-time outcome can be explained by ensemble size. A regression fitted on hindcast ensemble means of 4 to 11 members carries the attenuation due to their sampling noise into operations, where ensembles have up to 101 members and the noise is several times smaller. A single system calibrated in this way is over-damped and underconfident, and a multi-model regression also gives too little weight to the systems with the largest operational ensembles. This is the regression counterpart of the result of Weigel et al. (2008, 2009), who found that much of the benefit of multi-model combination comes from correcting the deficiencies of each ensemble and can be matched in part by recalibrating a single good model.

Two consequences follow for services and for the centres that supply them. Hindcast comparisons between a multi-model product and a single system are biased in favour of the multi-model product when the operational ensemble of the single system is much larger than its hindcast ensemble, and the bias grows with lead time. Model output statistics trained on reforecasts should also be corrected for the operational ensemble size. The correction of equations (14)–(15) requires only the individual hindcast members and the operational ensemble size, involves no additional tuning, and raised the weeks 3–4 CRPSS of ECMWF alone by 10 to 12%, an improvement comparable to that obtained from four additional models. It was devised after the independent period had been examined, and this benefit needs confirmation on new forecasts. For the producing centres, the result is an argument for larger hindcast ensembles, or at least for the routine distribution of individual members, so that users can estimate the noise of the hindcast mean.

With ensemble sizes made consistent, the blend remains better than ECMWF in week 2 and, at weeks 3–4, in winter and spring. The independent period does not support an average improvement of the weeks 3–4 forecast over the country from combining five systems with the present 101-member ECMWF ensemble. The case for a multi-model product in an operational service rests today on properties that were confirmed in the independent period: the gain in weeks 1 and 2, the complementary skill in the extratropical seasons, and the resilience to the absence or the upgrade of any one system, which the fallback regression handled in 13% of all cases and in 31% of those of the primary test.

The absence of gain from climate indices, flexible learners and state-dependent weights agrees with the conclusion of Mouatadid et al. (2023) for the United States that simple adaptive corrections of dynamical output are difficult to improve on. More skill over Mexico is likely to come from the transient predictability that the models lose after week 2 (section 4.5), for instance through a regression from the forecast MJO and circulation indices of the ensembles to regional rainfall.

## 6. Limitations and implications for operational use in Mexico

The independent period was used once for the pre-specified test, and the analyses made on it afterwards are exploratory. The size-aware calibration was motivated by the outcome of the test, and any redesign of the blend that incorporates it must be validated on forecasts issued after September 2026. The frozen blend has been issued every Monday and Thursday since December 2026 for the nine regions and the 32 states, with the confidence flag, under the name SUB-GEOSMET; the calibration and combination take a few minutes on a single workstation. These forecasts will provide the prospective sample on which the size-aware version and any later design are to be judged.

The samples are short. The hindcast covers 12 years and the independent period six, each with few El Niño and La Niña events, so the results stratified by region, season and ENSO state rest on small effective samples and the maps of Fig. 8 will change as years are added. The independent period also contains a change of model cycle and ensemble size in ECMWF, a La Niña followed by an El Niño, and a change in the schedule of the ECCC forecasts, whose effects cannot be separated. Operational systems are upgraded every one or two years; the experiment on training length indicates that four years of hindcasts from a new version suffice to re-estimate the regression, and the fallback to the remaining systems covers the interval.

The skill reported here is the skill that the dissemination channels of late 2026 would have allowed. The forecasts of 2020–2026 were taken from the archives after the fact, and the delays imposed on them are those of the S2S licence in force in December 2026, of the NOAA open-data archive and of the MSC Datamart. The S2S real-time forecasts were released with a longer delay in earlier years, so the product could not have been issued in this form throughout the period. The hindcasts are those of the 2025 model versions, whereas the forecasts were produced by the versions operational at the time, and any change of model climate or skill between versions is carried into the test. The UKMO and KMA forecasts were used as single start dates of four to eight members, without the lagged ensembles from which those centres build their own products, and GEFS with 11 of its 31 operational members; with the size-aware correction, fuller ensembles could add some skill, mainly in winter and spring, when these systems complement ECMWF. The product depends on five external sources and on licences that permit operational redistribution. With direct real-time access to the leading systems, through national membership or cooperation agreements, the skill of weeks 1 and 2 would increase by more than with any of the methodological changes considered here.

Verification over Mexico is limited by the observations. CHIRPS combines infrared estimates with a gauge network that is sparse in parts of the north and has changed over time, and the CPC analysis is also uncertain where gauges are few. The outcome of the primary test depended on the reference. The daily gauge archive of the national meteorological service (SMN/CONAGUA) was not used because its station records are not distributed as a quality-controlled gridded analysis, and building one was beyond the scope of this study, although a quality-controlled national analysis based on it would be the appropriate reference for an official product.

The statistical model has weaknesses that matter most in the dry season, which lasts six months or more over much of the country. The predictive distribution is Gaussian with constant variance in square-root space and ignores the ensemble spread. In arid regions and dry months it places appreciable mass below zero, weekly totals are often zero, and the seasonal-cycle reference itself assigns probabilities of 0.41 to 0.45 to the upper tercile, so that in operations tercile categories have to be defined relative to the reference. A censored, shifted gamma distribution (Scheuerer and Hamill, 2015) would be more appropriate. The Gaussian model is also overconfident for probabilities of wet extremes above about 0.25.

The predictand is a regional or state mean of weekly to monthly rainfall. Local and daily extremes, the track of individual tropical cyclones and the rainfall of a single cold front are outside the scope of the product, and it cannot replace medium-range warnings for civil protection. The 0.25° field is a statistical disaggregation whose correlation at weeks 3–4 is between 0.26 and 0.28 per cell in a hindcast experiment with three systems; it was not evaluated in the independent period and should be presented as a pattern, with decisions referred to the state or regional values. Only precipitation was treated.

The signal-plus-noise model treats members as exchangeable and the noise as uncorrelated between systems and independent of the signal, and the measured effect of ensemble size on the ECMWF correlation is larger than the model implies. The square root is taken of the ensemble mean, so the expectation of the predictor depends weakly on ensemble size, most where the ensemble mean is often zero. The noise fraction is estimated from half-ensembles of two or three members for ECCC, UKMO and KMA, one of which includes the control member for ECCC, and the ridge penalty was kept from the uncorrected fit. Part of the stratification by signal strength is a property of any regression forecast, and the flag should be communicated as a statement about the past performance of similar forecasts. Data-driven global models were not tested, because none offered a hindcast and a real-time stream usable under the constraints of section 2.

## 7. Conclusions

Sub-seasonal rainfall forecasts for Mexico were evaluated as they can be delivered, on a twice-weekly schedule with each system contributing its latest published run. On a common hindcast period ECMWF is the most skilful of six systems at every lead time, and three of the five systems retained have no probabilistic skill at weeks 3–4 until they are calibrated. A ridge-regression blend of five calibrated systems improves on calibrated ECMWF in every target period of the hindcast, with a weeks 3–4 anomaly correlation of 0.42 against 0.36. Climate indices, seasonal-model anomalies, initial-state circulation predictors, state-dependent weights and non-linear learners add no skill.

In the archived operational forecasts of 2020–2026 the product was at least as skilful as the hindcast indicated, with anomaly correlations of 0.77, 0.54 and 0.47 for week 1, week 2 and weeks 3–4. The blend was better than calibrated ECMWF in weeks 1 and 2 and better than equal weighting at all leads. At weeks 3–4 the pre-specified test was passed against CHIRPS ($p = 0.005$) and failed against the CPC gauge analysis ($p = 0.065$), the gain was limited to winter and spring over central and northern Mexico, and the correlation of the blend was no higher than that of ECMWF. The advantage of the blend at weeks 3–4 is therefore not confirmed.

Ensemble size accounts for much of this outcome. Operational ensembles are up to nine times larger than the hindcast ensembles on which the regressions are trained, and the sampling noise of the hindcast ensemble means biases the calibration of each system and the weights of the blend. An errors-in-variables correction for the known operational ensemble size raised the weeks 3–4 CRPSS of ECMWF alone from 0.107 to 0.120, and against this benchmark the blend keeps a significant advantage in week 2 and, at weeks 3–4, in winter and spring. Hindcasts with about ten members understate the weeks 3–4 skill of operational systems and overstate the benefit of combining them. This analysis followed the test and requires confirmation on new forecasts.

Beyond week 2 the skill is concentrated in forecasts that can be identified when they are issued. The quartile with the strongest predicted signal has a weeks 3–4 CRPSS of 0.26 and the correct sign in 80% of cases, in the independent period as in the hindcast, and the weakest quartile has none. Skill comes from the quasi-stationary, ENSO-related part of the circulation and is highest in summer over the south and the Pacific slope, and in winter and spring over the centre and north.

For a meteorological service, the results recommend calibrating every system against observations before any probability is issued, using the latest published run of several systems to offset dissemination delays, correcting the calibration for the operational ensemble size, and issuing the weeks 3–4 forecast together with a confidence flag based on signal strength. The operational system applies all of these except the size correction, which awaits prospective validation on its own forecasts from December 2026 onwards.

## Acknowledgments

M.L.R. thanks the Instituto de Astronomía y Meteorología of the Universidad de Guadalajara for the facilities provided for this research, and the Sistema Nacional de Investigadoras e Investigadores (SNII, Mexico) for its support. Computations were carried out on the computing server of Geosmet. This work is based on S2S data. S2S is a joint initiative of the World Weather Research Programme (WWRP) and the World Climate Research Programme (WCRP). The original S2S database is hosted at ECMWF as an extension of the TIGGE database.

## Funding

This research received no specific grant from any funding agency in the public, commercial or not-for-profit sectors.

## Author contributions

Mauricio López-Reyes: conceptualization; methodology; formal analysis; investigation; data curation; visualization; writing – original draft; writing – review and editing. Jonathan Jesús Martínez-Guzmán: software; validation; writing – review and editing.

## Use of artificial intelligence tools

Generative artificial intelligence tools were used to assist with data processing, with the automation of data downloads, and to improve the grammar and fluency of the text. The authors reviewed all of this material and take full responsibility for the content of the article.

## Data availability

The analysis code is archived at Zenodo (https://doi.org/10.5281/zenodo.25434885; López-Reyes, 2026b). The verification scores, the cross-validated and real-time predictions and the dated record of the pre-specified design are archived at Zenodo (https://doi.org/10.5281/zenodo.25434822; López-Reyes, 2026a). S2S hindcasts and forecasts are available from the ECMWF Data Store, and the GEFSv12 reforecast and operational GEFS forecasts from the NOAA Open Data Dissemination programme. CHIRPS is distributed by the Climate Hazards Center, University of California, Santa Barbara; the CPC Unified gauge analysis by NOAA PSL; ERA5 by the Copernicus Climate Change Service; and NMME hindcasts by Columbia University.

## Conflict of interest

Both authors are affiliated with Geosmet, a private meteorological agency that uses the forecasting system described here in its services.

## Permission to reproduce material from other sources

No material from other sources is reproduced in this article.

## Supporting information

Appendices S1–S7: data retrieval and processing; regionalization; additional predictors and their controls; record of the pre-specified design; specification of the post hoc analysis of ensemble size; additional methodological details; 30-day totals, midsummer drought, extremes and economic value. Tables S1–S11: forecasts used in the independent period; raw skill of the six systems; model-inclusion test; additions that did not improve the blend; sensitivity of the weeks 3–4 results; skill for state-mean rainfall; real-time skill by region and season; secondary hypotheses of the pre-specified design; noise fraction of the hindcast predictors; sensitivity of the primary test to the score and the bootstrap; confidence flag by season. Figures S1–S15: regionalization; raw skill by region and season; raw skill by ENSO state; reliability of raw probabilities; skill per grid cell; training length; rainfall anomaly anticipated by circulation class; wet extremes; post hoc analysis of ensemble size; seasonal maps for week 2 and days 8–28; lead-time summary of the six systems; target-period length and signal strength; extremes and economic value; midsummer drought; 30-day totals against NMME.

## Figure captions

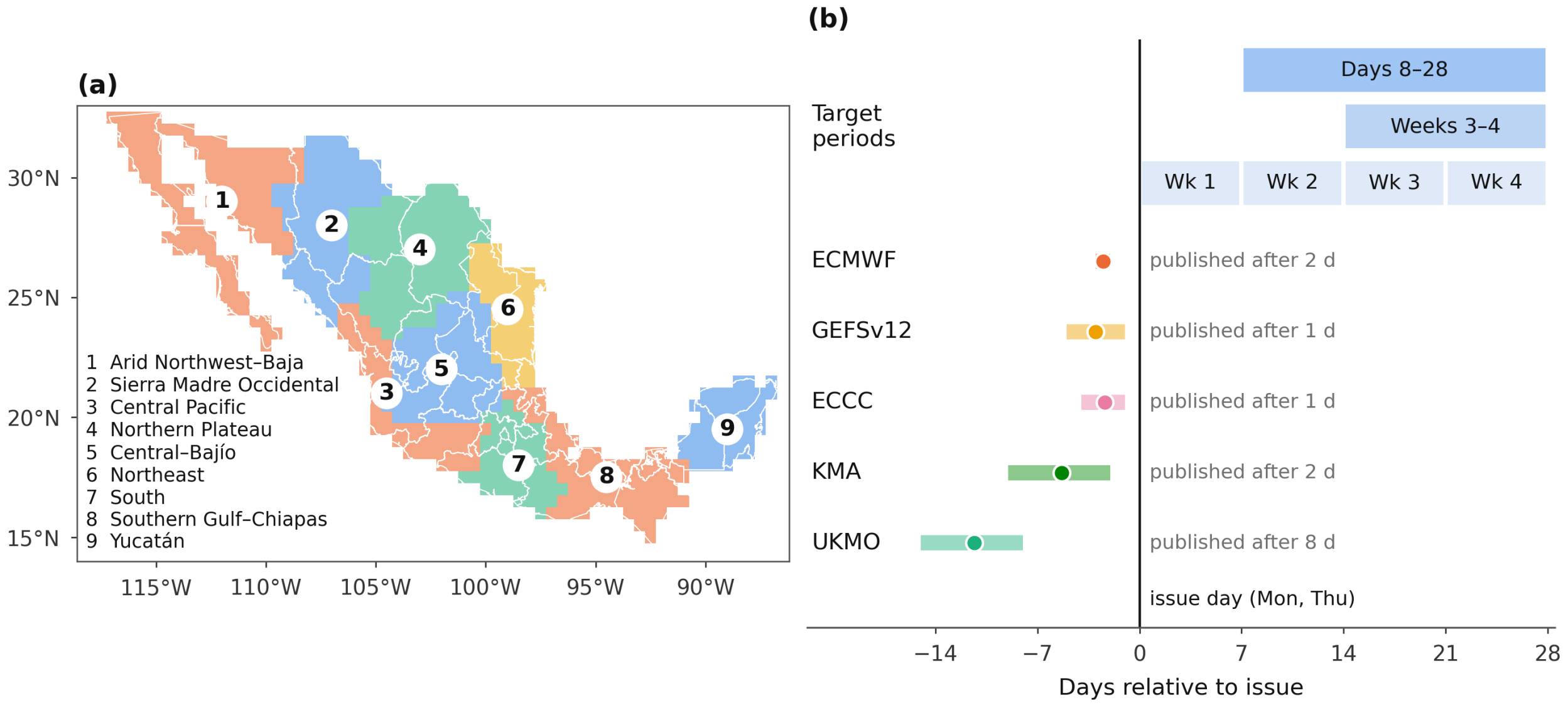

**Figure 1.** (a) The nine rainfall regions used in this study, obtained by contiguity-constrained clustering of weekly CHIRPS v3 anomalies; thin white lines are state boundaries. (b) Operational protocol. Forecasts are issued on Mondays and Thursdays for target periods counted from the issue day. For each model, the bar spans the range (minimum to 95th percentile) and the dot the mean age of the most recent published run in the 2005–2016 hindcast, given the publication delay indicated.

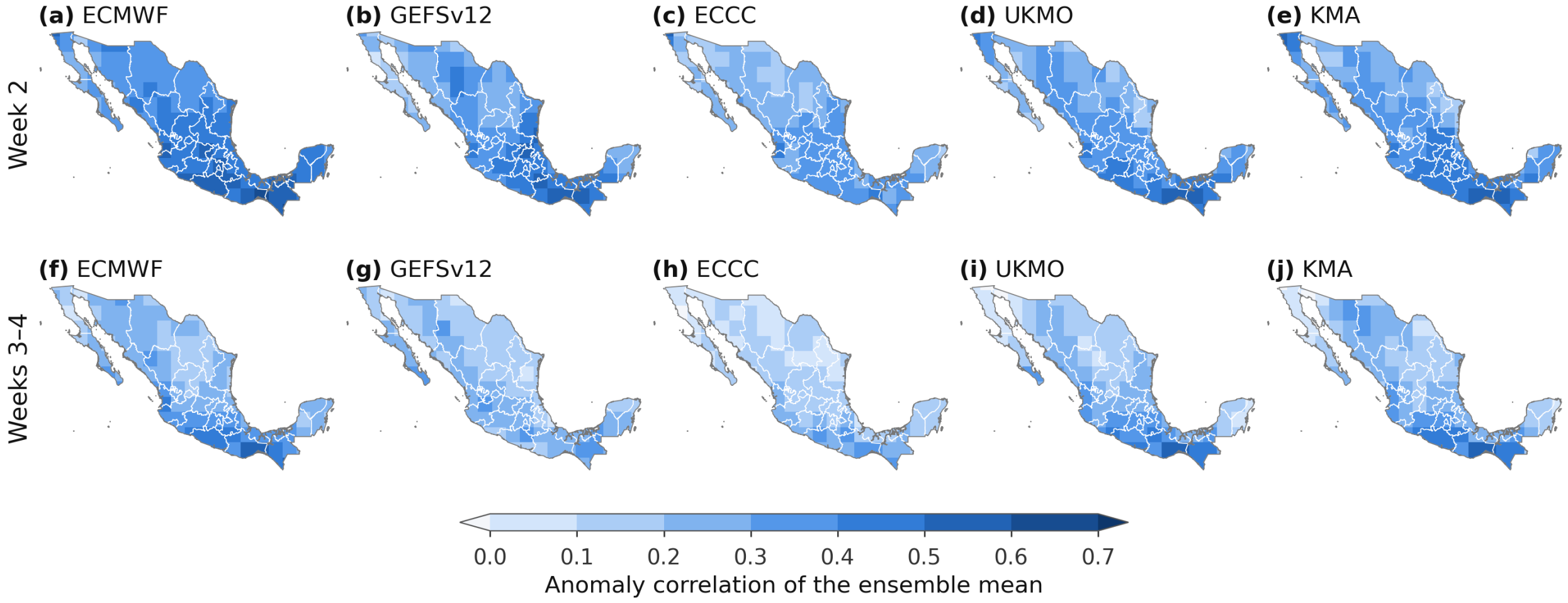

**Figure 2.** Anomaly correlation of the raw ensemble mean per 1.5° grid cell, common period 2005–2016, verified at the initialization dates of each system against CHIRPS v3. (a–e) Week 2 and (f–j) weeks 3–4 for ECMWF, GEFSv12, ECCC, UKMO and KMA. Thin white lines are state boundaries.

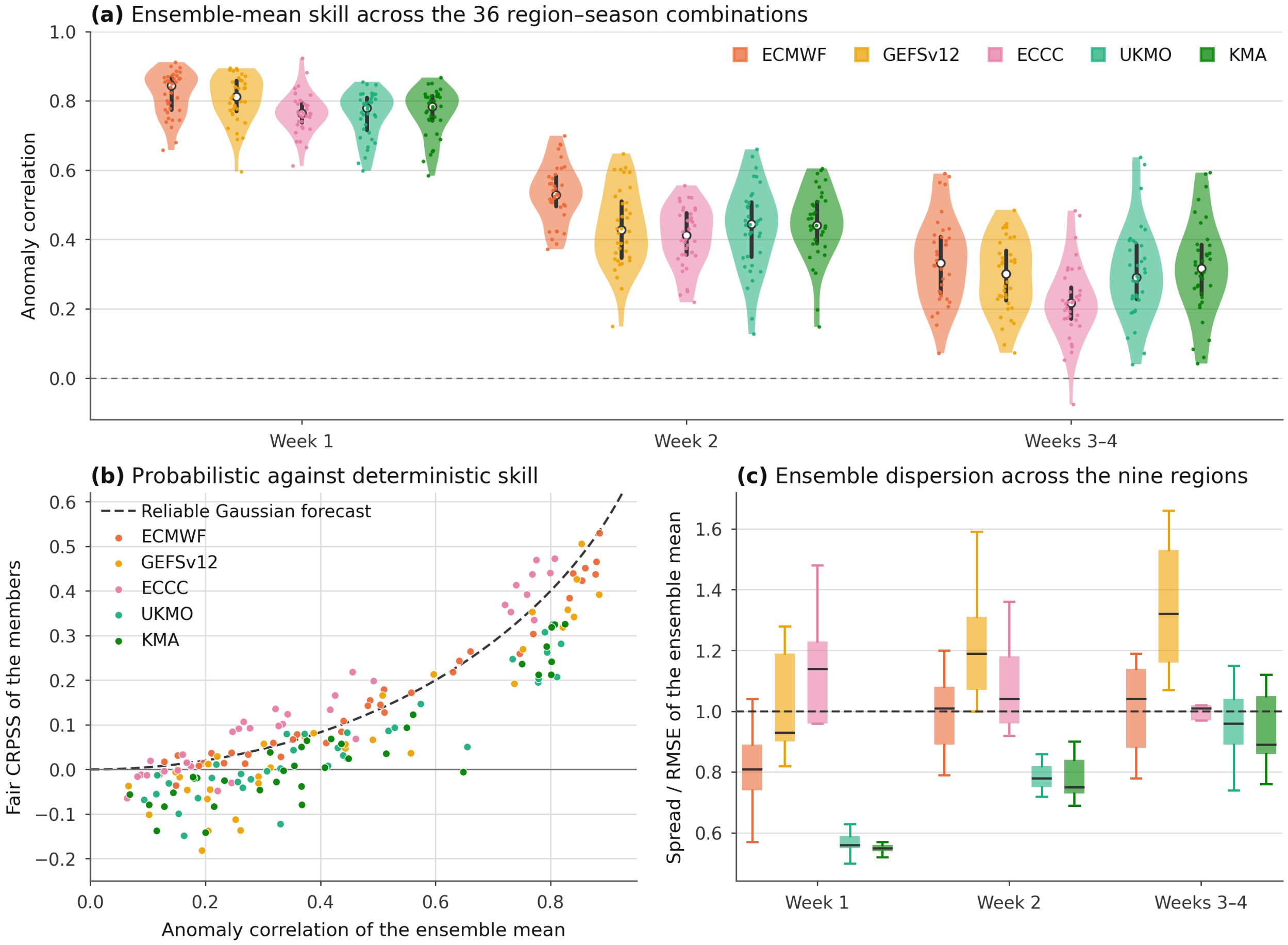

**Figure 3.** Raw skill of the five systems retained in the blend, common period 2005–2016, at their initialization dates. (a) Anomaly correlation of the ensemble mean in the 36 region–season combinations (dots), with their distribution (shading), interquartile range (bar) and median

(circle). (b) Fair CRPSS of the mean-bias-corrected members against the anomaly correlation of the ensemble mean, for each region and each of weeks 1 to 4; the dashed curve is the CRPSS of a reliable Gaussian forecast with that correlation, $1 - (1 - \mathrm{ACC}^2)^{1/2}$. (c) Ratio of ensemble spread to the root-mean-square error of the ensemble mean across the nine regions (box: interquartile range; line: median; whiskers: range); 1 indicates a well-dispersed ensemble.

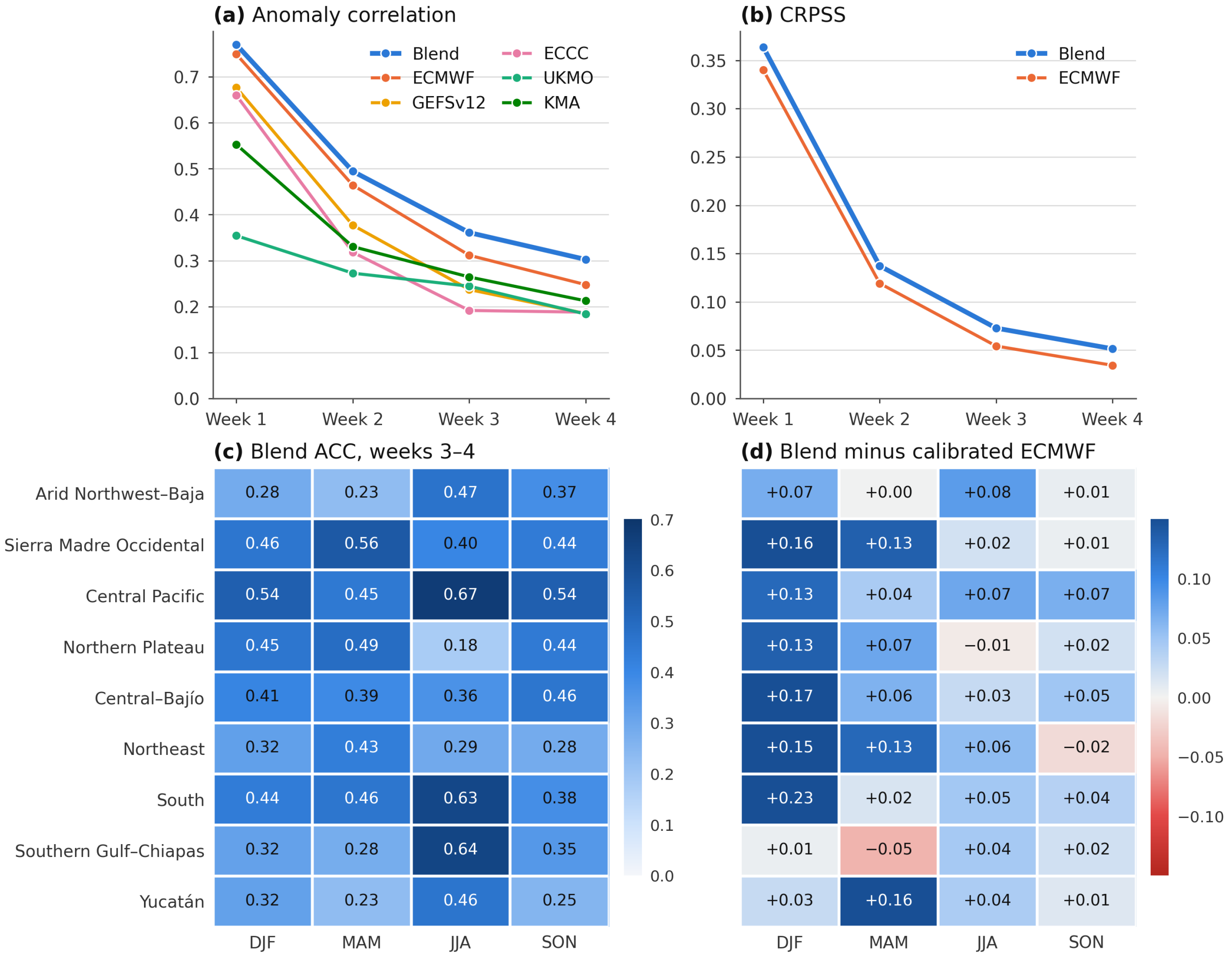

**Figure 4.** Skill under the operational protocol, 2005–2016. (a) Anomaly correlation of each calibrated model and of the five-model blend, mean of nine regions. (b) CRPSS of calibrated ECMWF and of the blend relative to the seasonal-cycle reference. (c) Anomaly correlation of the blend for weeks 3–4 by region and season of the target period. (d) Difference between the blend and calibrated ECMWF.

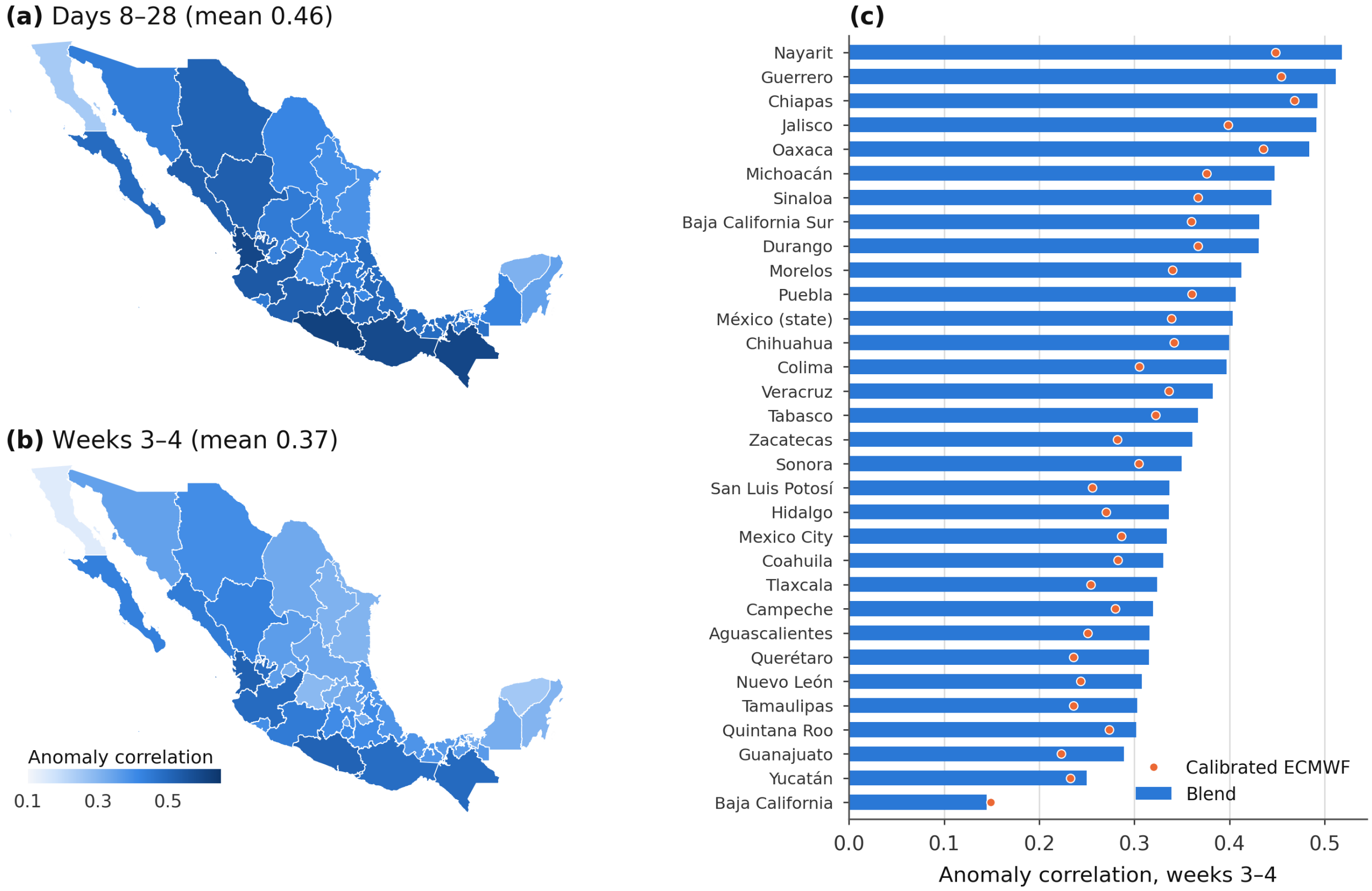

**Figure 5.** Anomaly correlation of the blend for state-mean rainfall: (a) days 8–28 and (b) weeks 3–4. (c) Weeks 3–4 by state; dots show calibrated ECMWF.

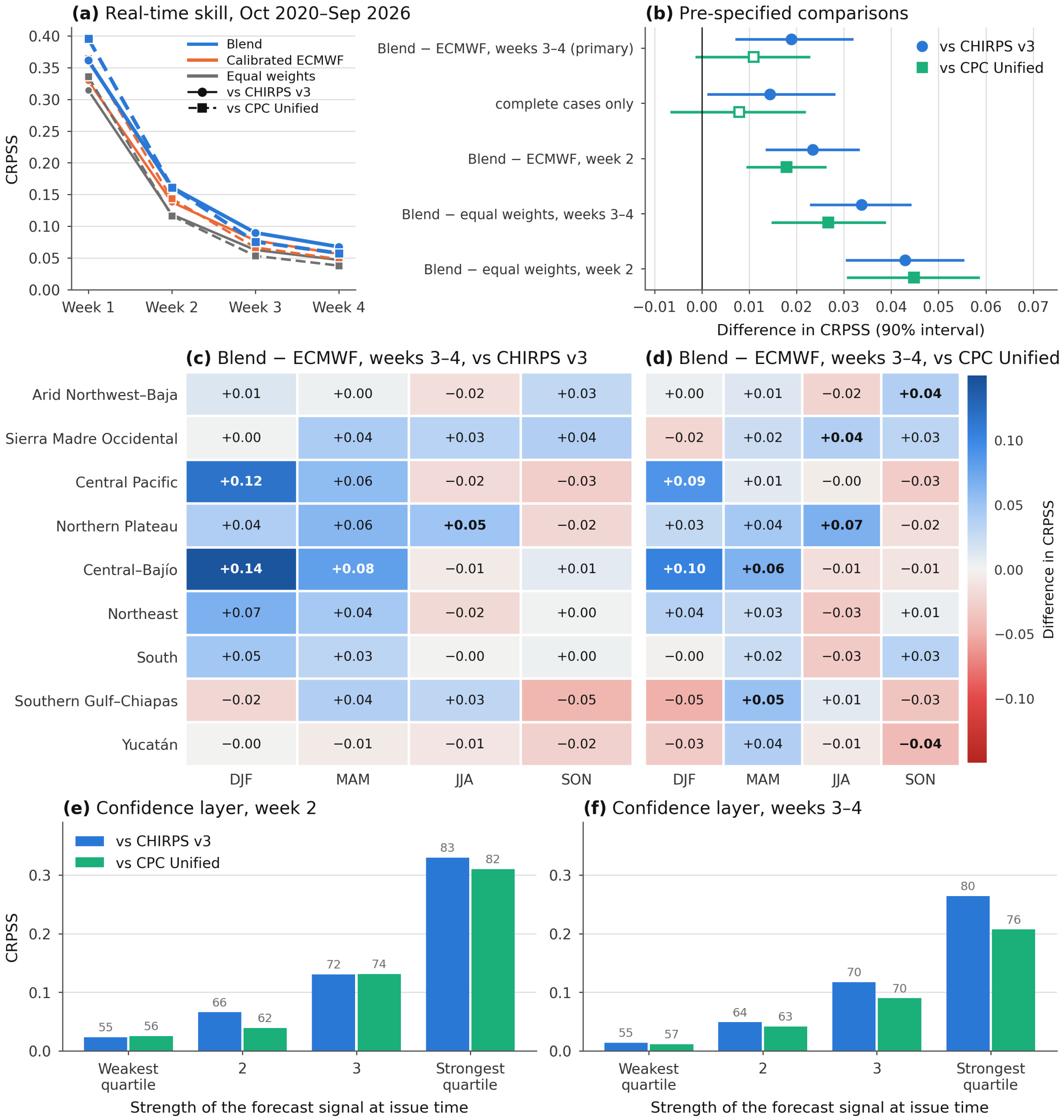

**Figure 6.** Independent period, operational forecasts of October 2020–September 2026 (622 issue dates; coefficients from the 2005–2016 hindcast). (a) CRPSS by target week for the blend, calibrated ECMWF and the equal-weight combination, against CHIRPS v3 (solid) and CPC Unified (dashed). (b) Pre-specified comparisons: difference in CRPSS with 90% intervals from a year-month block bootstrap; filled symbols indicate one-sided $p < 0.05$. (c, d) Difference in weeks 3–4 CRPSS between the blend and calibrated ECMWF by region and season of the target period, against CHIRPS and CPC; bold values are significant with the false discovery rate controlled at 10%. (e, f) CRPSS of the blend by quartile of signal strength at issue time, with quartile boundaries from the hindcast, for week 2 and weeks 3–4; the numbers above the bars are the percentage of forecasts with the correct anomaly sign.

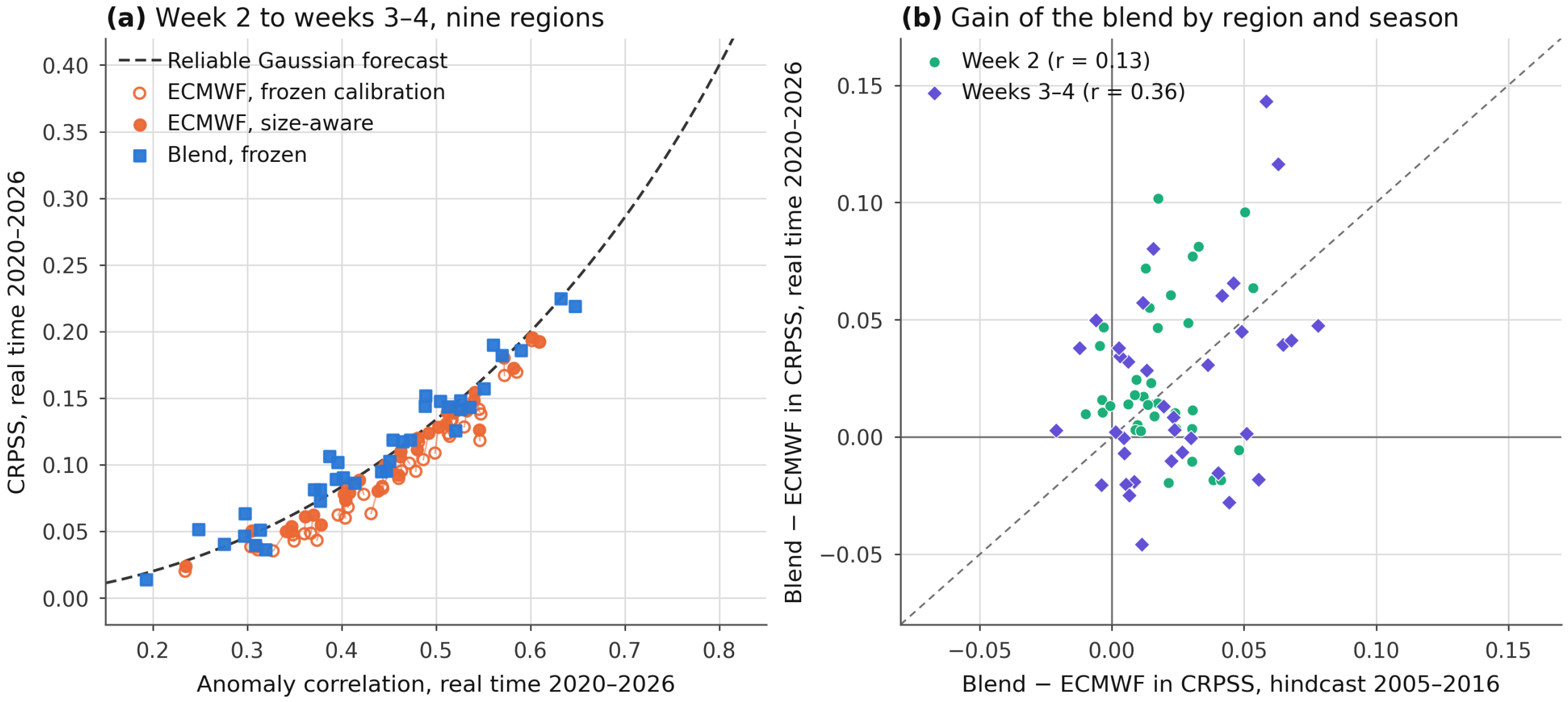

**Figure 7.** Post hoc analysis of ensemble size in the independent period, against CHIRPS v3. (a) CRPSS against anomaly correlation for each of the nine regions and for week 2, week 3, week 4 and weeks 3–4: calibrated ECMWF with the frozen regression (open circles) and with the size-aware correction of equations (14)–(15) (filled circles, joined to the corresponding open circle), and the frozen blend (squares). The dashed curve is the CRPSS of a reliable Gaussian forecast with that correlation. (b) Difference in CRPSS between the blend and calibrated ECMWF in each of the 36 region–season combinations: cross-validated hindcast (abscissa) against the independent period (ordinate), for week 2 and weeks 3–4; r is the correlation between the two.

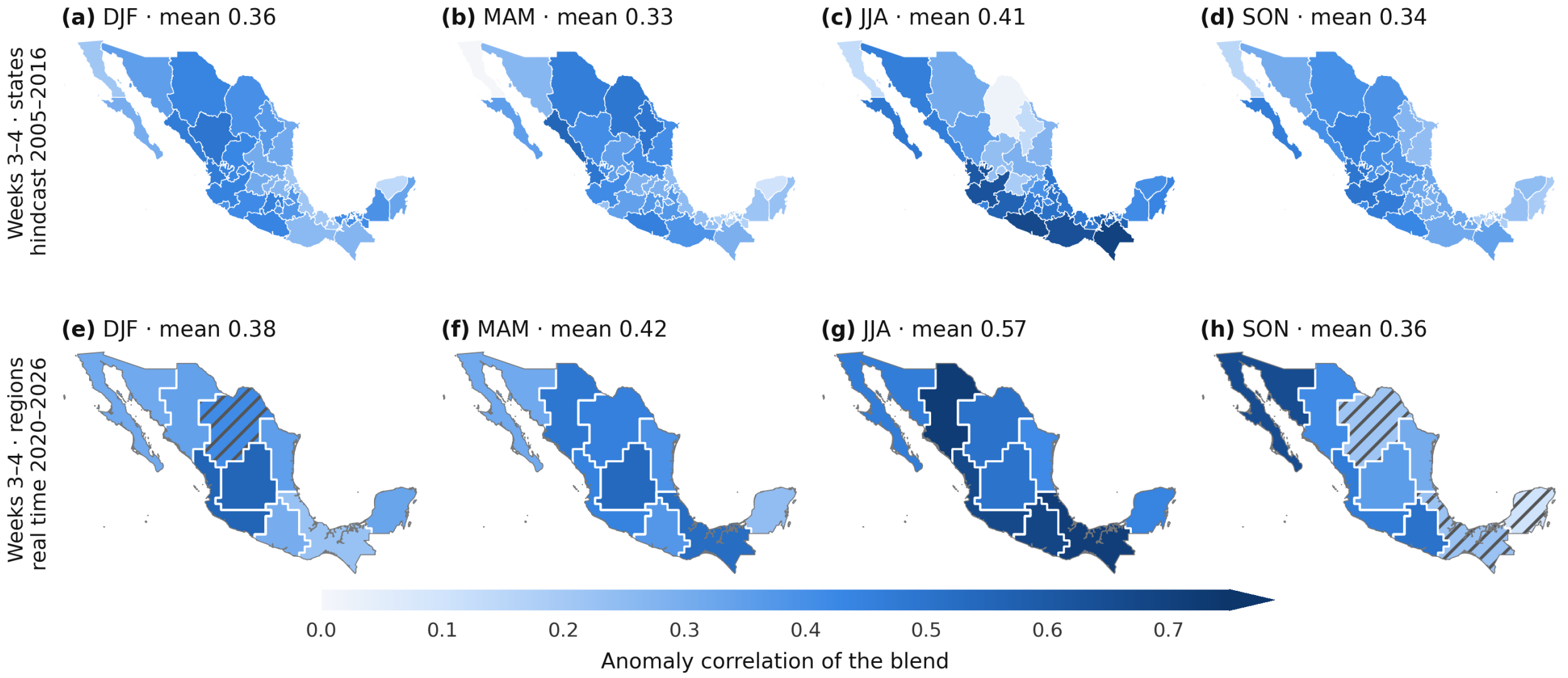

**Figure 8.** Anomaly correlation of the blend for weeks 3–4 by season of the target period. (a–d) State-mean rainfall in the 2005–2016 hindcast (cross-validated, operational protocol). (e–h) Regional rainfall in the independent period 2020–2026, against CHIRPS v3; hatching marks regions whose correlation cannot be distinguished from zero (lower bound of the 90% bootstrap interval at or below zero). The mean over states or regions is given above each panel.